\documentclass[a4paper,onecolumn,11pt,unpublished]{quantumarticle}
\pdfoutput=1
\usepackage[utf8]{inputenc}
\usepackage[english]{babel}
\usepackage[T1]{fontenc}
\usepackage{amsmath, amsfonts, amsthm, amssymb, bbm}
\usepackage[numbers,sort&compress]{natbib}
\usepackage{hyperref}
\usepackage{graphicx}
\graphicspath{{figures/}}
\usepackage{tikz}
\usetikzlibrary{calc,arrows.meta,decorations.markings}

\newtheorem{definition}{Definition}
\newtheorem{proposition}{Proposition}
\newtheorem{lemma}{Lemma}

\makeatletter
\newcommand{\equalcontrib}{\listcsgadd{author\@currentauthornumber affiliations}{$\ast$}}
\makeatother

\begin{document}

\title{Increasing the Distance of qLDPC Codes Using Time Vortices}

\author{Shoham Jacoby}
\email{shohamjac@gmail.com}
\orcid{0009-0004-0152-2334}
\affiliation{Racah Institute of Physics, The Hebrew University of Jerusalem, Jerusalem 91904, Israel}
\equalcontrib
\author{Gilad Kishony}
\orcid{0000-0002-2181-587X}
\affiliation{Department of Condensed Matter Physics, Weizmann Institute of Science, Rehovot 7610001, Israel}
\equalcontrib
\author{Alex Retzker}
\orcid{0000-0002-7291-7120}
\affiliation{Racah Institute of Physics, The Hebrew University of Jerusalem, Jerusalem 91904, Israel}
\maketitle
{\renewcommand{\thefootnote}{$\ast$}\footnotetext{These authors contributed equally.}}

\begin{abstract}
  Instead of measuring all checks simultaneously, time vortices are space-time defects obtained by staggering the syndrome-extraction schedule of a quantum code.
  Here, we show that time vortices can increase the distance of qLDPC codes without adding a single qubit or check.
  We find vortices that increase the distance of several hypergraph product and bivariate bicycle codes, and show that they can lower their logical error rates by up to $8\times$ under circuit-level noise for error rates of $p {=} 1{\times} 10^{-3}$.
\end{abstract}

\section{Introduction}

Fault-tolerant quantum computers will store logical qubits in quantum memories: the logical qubits are encoded redundantly in a larger number of physical qubits, and parity checks are measured repeatedly to detect and correct errors~\cite{Kitaev2003Anyons,Preskill1998Reliable,Terhal2015Memories}.
Quantum low-density parity-check (qLDPC) codes are promising candidates for such memories, since a single code block can encode many logical qubits while keeping a large distance~\cite{kovalev2013bicycle_codes,BreuckmannEberhardt2021QLDPC}.
Two prominent families, bivariate bicycle (BB) codes~\cite{Bravyi_2024BB_codes} and hypergraph-product (HGP) codes~\cite{TillichZemor2014}, offer competitive parameters at block sizes within reach of near-term hardware.

The protection a memory offers is set by its distance, the smallest number of faults that cause an undetected logical error.
A larger distance gives a lower logical error rate, but it usually costs additional physical qubits.
What matters in practice is the circuit distance, which counts faults anywhere in the syndrome-extraction circuit.
It therefore depends not only on the code but also on how its checks are measured.
The measurement schedule is usually treated as a liability, to be chosen so that it does not lower the distance, for example by avoiding harmful hook errors~\cite{KishonyFowler2026Surface,LiuEtAl2026AlphaSyndrome}.
Here we treat it as a resource: we show that changing only the timing of the syndrome-extraction schedule can raise the distance of some qLDPC codes, without adding any qubits or checks.

The tool is a \emph{time vortex}~\cite{Kishony_2026_vortex}, which staggers the syndrome-extraction schedule with a position-dependent delay.
The delay is defined modulo one round and varies slowly between neighboring qubits, yet it can add up to a whole number of rounds around certain closed loops.
This winding is the topological signature of the vortex: no smooth deformation of the delays removes it.
A logical operator that runs along such a loop picks up a net time shift, which must be bridged by additional measurement faults, increasing its spacetime weight.
Ref.~\cite{Kishony_2026_vortex} used this mechanism to raise the circuit distance of the toric and Floquet honeycomb codes.
In this work we extend time vortices to qLDPC codes, using two techniques.

First, we add a time vortex to each of the two classical codes that make up an HGP code, and combine them.
We find that this construction can increase the distance of all three HGP codes of Ref.~\cite{KangEtAl2025QUITS} by one.
In circuit-level memory simulations at $p=1\times10^{-3}$, the vortexed codes reach a ${\sim}2{-}8\times$ lower logical error rate than the original ones.

Second, we use the geometric picture of BB codes as local codes on a 4D torus, and add a time vortex to this lattice.
Under phenomenological noise, we find vortices that raise the distance of several BB codes by up to 3, from 10 to 13 for the $[[108,8,10]]$ code.
Under circuit-level noise, however, mid-circuit faults in BB codes form shortcuts, and we could not obtain a circuit-level distance increase.
Nonetheless, we find that even without a circuit-level distance increase, the vortexed BB codes can reach a lower logical error rate under circuit-level noise. Specifically, we find ${\sim}4\times$ improvements at $p=1\times10^{-3}$ for both the $[[108,8,10]]$ code and the $[[144,12,12]]$ gross code.

The rest of the paper is organized as follows.
Section~\ref{sec:vortex} reviews time vortices and the noise models we use.
Section~\ref{sec:hgp} constructs vortexed HGP codes and benchmarks them under circuit-level noise.
Section~\ref{sec:bb} describes BB codes as local codes on a 4D torus, and Sec.~\ref{sec:bb_vortex} adds time vortices to them.
Section~\ref{sec:conclusion} concludes.

\section{Time vortex on qLDPC codes}
\label{sec:vortex}

\subsection{Time vortices}

A \emph{time vortex} is a space-time defect obtained by introducing a smoothly varying, spatially dependent delay into the syndrome-extraction schedule. Instead of measuring all checks simultaneously, we stagger their measurement times while leaving the local circuit structure unchanged.

Time vortices were first introduced in the context of quantum error
correction in Ref.~\cite{Kishony_2026_vortex}, for topological codes embedded on a torus such as the toric code~\cite{Kitaev2003Anyons} and the Floquet honeycomb code~\cite{HastingsHaah2021Honeycomb}. They showed that the circuit distance of these codes can be increased by introducing delays that vary linearly with position along both axes of the torus.
Specifically, the check at position $n$ is delayed by $\tau \cdot n$ rounds, where $\tau$ is a fixed slope vector: time advances along a tilted plane over space rather than a flat one. 

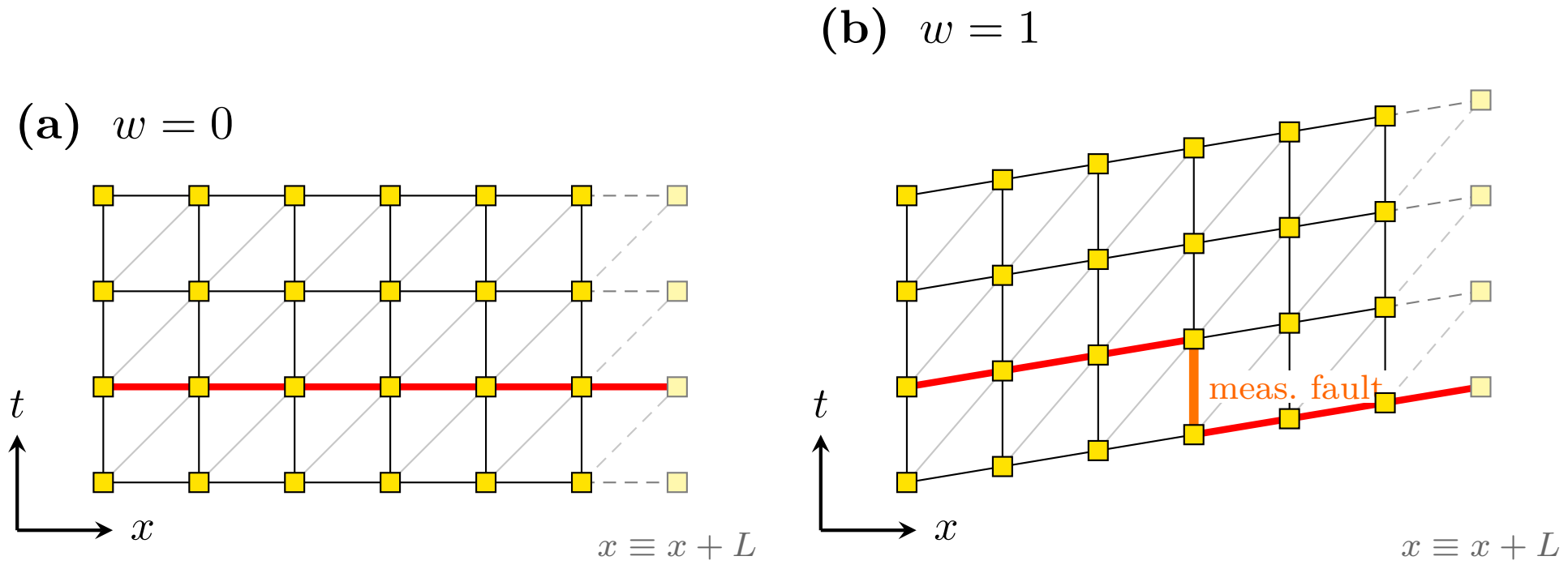
\begin{figure}[htb]
  \centering
\begin{tikzpicture}[
    detector/.style={rectangle, fill=yellow!85!orange, draw=black, thin,
                     minimum size=4.5pt, inner sep=0pt},
    spaceedge/.style={black, thin},
    timeedge/.style={black, thin},
    ghostedge/.style={black!50, thin, densely dashed},
    diagedge/.style={black!22, thin},
    ghostdiag/.style={black!22, thin, densely dashed},
    logical/.style={red, line width=1.6pt},
    measfault/.style={orange!90!red, line width=2.2pt},
    axis/.style={->, >=stealth, thick},
    x=0.78cm, y=0.78cm
  ]
  \def\L{6}   
  \def\T{3}   

  \begin{scope}[shift={(0,0)}]
    \node[anchor=base west] at (-1.1, 3.6) {\textbf{(a)}\; $w=0$};
    \foreach \t in {0,...,2} {
      \pgfmathtruncatemacro{\tn}{\t+1}
      \foreach \x in {0,...,5} {
        \pgfmathtruncatemacro{\xn}{\x+1}
        \ifnum\x=5 \def\dstyle{ghostdiag}\else \def\dstyle{diagedge}\fi
        \draw[\dstyle] (\x,\t) -- (\xn,\tn);
      }
    }
    \foreach \t in {0,...,\T} {
      \foreach \x in {0,...,4} {
        \pgfmathtruncatemacro{\xn}{\x+1}
        \draw[spaceedge] (\x,\t) -- (\xn,\t);
      }
      \draw[ghostedge] (5,\t) -- (6,\t); 
    }
    \foreach \x in {0,...,5} {
      \foreach \t in {0,...,2} {
        \pgfmathtruncatemacro{\tn}{\t+1}
        \draw[timeedge] (\x,\t) -- (\x,\tn);
      }
    }
    \draw[logical] (0,1) -- (6,1);
    \foreach \x in {0,...,5} {
      \foreach \t in {0,...,\T} { \node[detector] at (\x,\t) {}; }
    }
    \foreach \t in {0,...,\T} { \node[detector, draw=black!50, fill=yellow!40] at (6,\t) {}; }
    \node[black!60, font=\scriptsize, anchor=north] at (6, -0.35) {$x \equiv x+L$};
    \draw[axis] (-0.9,-0.5) -- (0.1,-0.5) node[right, font=\small] {$x$};
    \draw[axis] (-0.9,-0.5) -- (-0.9,0.5) node[above, font=\small] {$t$};
  \end{scope}

  \begin{scope}[shift={(8.4,0)}]
    \node[anchor=base west] at (-1.1, 4.6) {\textbf{(b)}\; $w=1$};
    \foreach \t in {0,...,2} {
      \pgfmathtruncatemacro{\tn}{\t+1}
      \foreach \x in {0,...,5} {
        \pgfmathtruncatemacro{\xn}{\x+1}
        \pgfmathsetmacro{\ya}{\t + \x/\L}
        \pgfmathsetmacro{\yb}{\tn + \xn/\L}
        \ifnum\x=5 \def\dstyle{ghostdiag}\else \def\dstyle{diagedge}\fi
        \draw[\dstyle] (\x,\ya) -- (\xn,\yb);
      }
    }
    \foreach \t in {0,...,\T} {
      \foreach \x in {0,...,4} {
        \pgfmathtruncatemacro{\xn}{\x+1}
        \pgfmathsetmacro{\ya}{\t + \x/\L}
        \pgfmathsetmacro{\yb}{\t + \xn/\L}
        \draw[spaceedge] (\x,\ya) -- (\xn,\yb);
      }
      \pgfmathsetmacro{\ya}{\t + 5/\L}
      \pgfmathsetmacro{\yb}{\t + 1}
      \draw[ghostedge] (5,\ya) -- (6,\yb);
    }
    \foreach \x in {0,...,5} {
      \foreach \t in {0,...,2} {
        \pgfmathtruncatemacro{\tn}{\t+1}
        \pgfmathsetmacro{\ya}{\t + \x/\L}
        \pgfmathsetmacro{\yb}{\tn + \x/\L}
        \draw[timeedge] (\x,\ya) -- (\x,\yb);
      }
    }
    \foreach \x in {0,1,2} {
      \pgfmathtruncatemacro{\xn}{\x+1}
      \pgfmathsetmacro{\ya}{1 + \x/\L}
      \pgfmathsetmacro{\yb}{1 + \xn/\L}
      \draw[logical] (\x,\ya) -- (\xn,\yb);
    }
    \draw[measfault] (3,1.5) -- (3,0.5);
    \foreach \x in {3,4,5} {
      \pgfmathtruncatemacro{\xn}{\x+1}
      \pgfmathsetmacro{\ya}{\x/\L}
      \pgfmathsetmacro{\yb}{\xn/\L}
      \draw[logical] (\x,\ya) -- (\xn,\yb);
    }
    \node[orange!80!red, font=\scriptsize, anchor=west, fill=white,
          inner sep=1pt] at (3.1, 1.0) {meas.\ fault};
    \foreach \x in {0,...,5} {
      \foreach \t in {0,...,\T} {
        \pgfmathsetmacro{\ya}{\t + \x/\L}
        \node[detector] at (\x,\ya) {};
      }
    }
    \foreach \t in {0,...,\T} {
      \pgfmathsetmacro{\ya}{\t + 1}
      \node[detector, draw=black!50, fill=yellow!40] at (6,\ya) {};
    }
    \node[black!60, font=\scriptsize, anchor=north] at (6, -0.35) {$x \equiv x+L$};
    \draw[axis] (-0.9,-0.5) -- (0.1,-0.5) node[right, font=\small] {$x$};
    \draw[axis] (-0.9,-0.5) -- (-0.9,0.5) node[above, font=\small] {$t$};
  \end{scope}
\end{tikzpicture}
  \caption{Adapted from Ref.~\cite{Kishony_2026_vortex}. The time-vortex mechanism on the toric code, shown as a side view
  ($x$--$t$ plane) of the matching graph of the detectors of one Pauli type ($X$ or $Z$). Yellow
  squares are detectors; horizontal edges are data-qubit errors between
  rounds, vertical edges are measurement errors, and the faint diagonal
  edges are circuit-level errors occurring midway through the
  syndrome-extraction circuit.
  The torus is periodic in $x$: the faded column is a copy of the first
  (dashed edges). \textbf{(a)}~Without a vortex, a logical error (red) is a
  non-contractible path that closes within a single time slice, using $L$
  data faults only. \textbf{(b)}~With one vortex ($w = 1$) the time slices
  are sheared by one full round per wrap of the torus. The same logical path
  returns one round out of sync and can only close by additionally
  traversing a time-like edge [a measurement fault (orange)] raising the
  minimal weight of an undetectable logical error from $L$ to $L + |w|$.
  The diagonals cannot replace the measurement fault, since they climb
  forward in time along the same direction as the shear; for a vortex of the
  opposite sign a single diagonal would absorb the mismatch, and the distance
  would not increase.}
  \label{fig:toric_vortex}
\end{figure}

The mechanism by which a vortex increases the circuit distance is topological.
A logical error of the toric code is a non-contractible loop, and without a vortex it can be inserted within a single time slice using data faults alone. 
With a vortex, a loop 
which picks up a delay along its path
cannot close within one slice of time: it returns $\Delta$
rounds out of sync, where $\Delta$ is the total delay accumulated around the loop. 
Each round of mismatch must be absorbed by a
measurement fault. The shortest undetectable logical error therefore costs
$|\Delta|$ additional faults: the circuit distance increases while the
underlying code, and in particular its spatial distance, is unchanged.
We present a visualization of the time vortex mechanism on the toric code in Fig.~\ref{fig:toric_vortex}.

However, extending this approach to codes that encode many logical qubits per block is not straightforward: the vortex must increase the minimum weight of all nontrivial logical operators simultaneously. Moreover, logical operators in most high-rate qLDPC codes lack the simple topological structure of those in the toric code, making the mechanism behind a vortex-induced distance gain less transparent.

In this work we define a time vortex as a delay assignment on the Tanner
graph of the code. Our starting point is a standard syndrome-extraction
circuit: in every round each check couples, via two-qubit gates, to each of
its data qubits and is then measured, and detectors compare consecutive
outcomes of the same check.

\begin{definition}[Delayed circuit]
  \label{def:delayed_circuit}
  Let $\delta: \text{qubits} \cup \text{checks} \rightarrow\mathbb R/\mathbb Z$
  be a circle-valued function on the vertices of the Tanner graph, in units
  of one round. The \emph{delayed circuit} is obtained from the standard one
  by shifting every gate on data qubit $q$ forward in time by $\delta(q)$
  rounds. Each check is still measured once per round, as soon as it has
  coupled once to each of its data qubits, and detectors compare consecutive
  outcomes of the same check, as before.%
  \footnote{The delays $\delta(c)$ on the check qubits do not shift any gate. However, they can be used to determine the ordering of the CNOT gates for some of the circuits (see Sec.~\ref{sec:circuit-level-noise}).}
\end{definition}

First, shifting a qubit or a check by a whole number of rounds does not
change the circuit; it only relabels the round to which each of its
operations belongs. 
Only $\delta \bmod 1$ matters, which is why we take $\delta$ to be circle-valued on the vertices of the Tanner graph.

Second, for the delayed circuit to remain a valid syndrome-extraction
circuit, the delay must vary slowly. Specifically, a large delay might result in order change of two syndrome extraction gates which do not commute, which would render the stabilizer measurement invalid.
To ease this problem, most of our circuits couple each data qubit to all of its $X$ checks before any of its $Z$ checks. Then, within a round, every $X$ check acts on a shared data qubit before every $Z$ check, so an $X$ check and a $Z$ check can only swap order on a shared qubit if the delays pair them with gates from different rounds of that qubit.

These small local delays can nevertheless add up to a nonzero total delay, a \emph{holonomy}, around closed loops of the code (Sec.~\ref{sec:bb-holonomy}). A logical operator that runs along such a loop picks up this delay, which must be absorbed by additional measurement faults, and this can increase the circuit distance of the code.
For codes that encode many logical qubits, a vortex can raise the distance of some logical classes more than others; Appendix~\ref{app:distance_profile} quantifies this with the distance profile.

\subsection{Under circuit-level noise} \label{sec:circuit-level-noise}

While the idealized time vortex can be thought of in terms of data qubits and measurement faults, in practice we need to implement it using realistic syndrome-extraction circuits. In these circuits, each check is measured by an ancilla qubit that interacts with its neighboring data qubits via CNOT gates, which can introduce errors. The order in which these CNOT gates are applied can affect the propagation of errors and the overall performance of the code.

Here, we highlight two important aspects of the CNOT ordering:

\begin{enumerate}
  \item Errors on \textbf{ancilla qubits} can propagate to multiple data qubits, creating correlated errors known as hook errors~\cite{KishonyFowler2026Surface,KishonyFowler2026Color,LiuEtAl2026AlphaSyndrome}.
  The order of CNOTs determines the possible correlations between these errors.
  \item Errors on the \textbf{data qubits} can connect checks from different rounds, potentially allowing for shortcuts through the detector graph that bypass the intended holonomy of the time vortex.  We term these errors \emph{diagonal errors}.
  Those are the diagonals in Fig.~\ref{fig:toric_vortex}.
  In a static code, diagonal errors do not affect the circuit-level distance: a logical error only needs to span the code in space, so the time offset of a diagonal is irrelevant. With a vortex, a logical error must also bridge a timing mismatch, and a diagonal that steps in time in the direction of the mismatch bridges part of it without a measurement fault (Fig.~\ref{fig:toric_vortex}).
\end{enumerate}

To combat these, we need to choose a CNOT ordering that minimizes the impact of these error propagation effects.

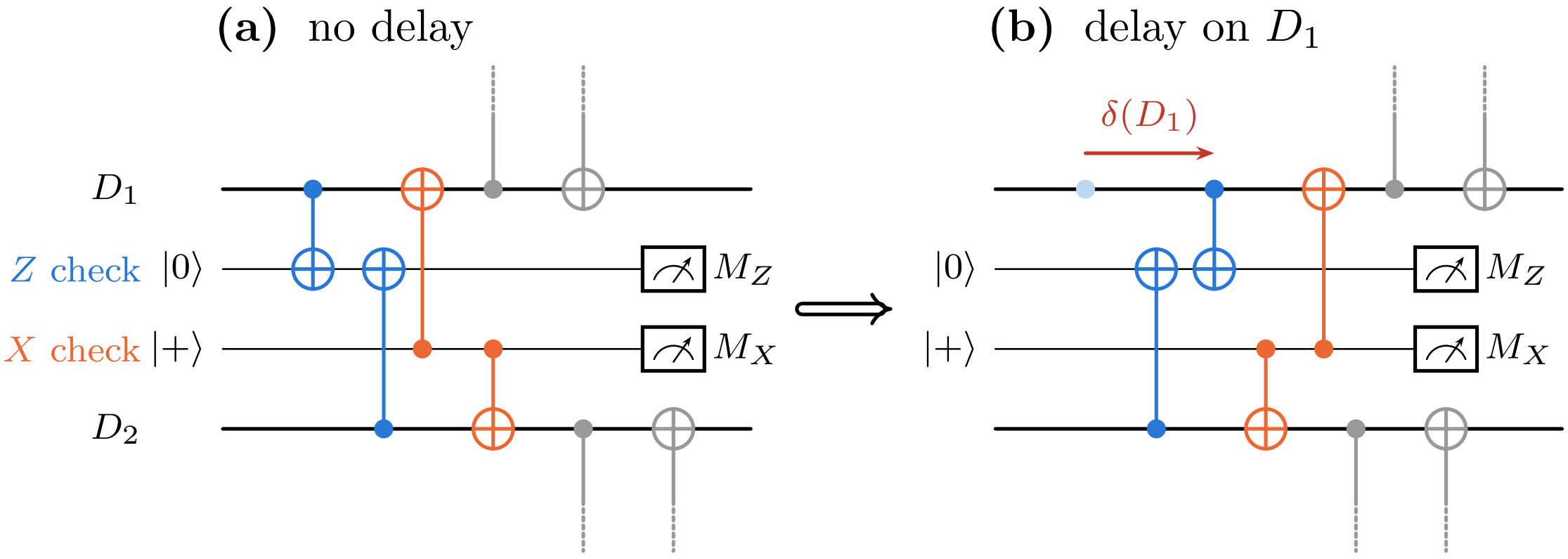
\begin{figure}[htb]
  \centering
  \resizebox{\linewidth}{!}{
\begin{tikzpicture}[x=0.5cm, y=0.62cm, line cap=round]
  \definecolor{tvZ}{HTML}{2A78D6}
  \definecolor{tvX}{HTML}{EB6834}
  \definecolor{tvShift}{HTML}{C0392B}
  \def\tvcnotZ#1#2{%
    \draw[tvZ, thick] (#1,#2) -- (#1,2);
    \fill[tvZ] (#1,#2) circle (2.1pt);
    \draw[tvZ, thick, fill=white] (#1,2) circle (4.4pt);
    \draw[tvZ, thick] ($(#1,2)+(-4.4pt,0)$) -- ($(#1,2)+(4.4pt,0)$)
                      ($(#1,2)+(0,-4.4pt)$) -- ($(#1,2)+(0,4.4pt)$);}
  \def\tvcnotX#1#2{%
    \draw[tvX, thick] (#1,1) -- (#1,#2);
    \fill[tvX] (#1,1) circle (2.1pt);
    \draw[tvX, thick, fill=white] (#1,#2) circle (4.4pt);
    \draw[tvX, thick] ($(#1,#2)+(-4.4pt,0)$) -- ($(#1,#2)+(4.4pt,0)$)
                      ($(#1,#2)+(0,-4.4pt)$) -- ($(#1,#2)+(0,4.4pt)$);}
  \def\tvother#1#2#3{%
    \draw[black!40, thick] (#1,#2) -- (#1,#3);
    \pgfmathsetmacro{\tvend}{#3+0.7*(#3-#2)}%
    \draw[black!40, thick, densely dotted] (#1,#3) -- (#1,\tvend);
    \fill[black!40] (#1,#2) circle (2.1pt);}
  \def\tvothertarg#1#2#3{%
    \draw[black!40, thick] (#1,#2) -- (#1,#3);
    \pgfmathsetmacro{\tvend}{#3+0.7*(#3-#2)}%
    \draw[black!40, thick, densely dotted] (#1,#3) -- (#1,\tvend);
    \draw[black!40, thick, fill=white] (#1,#2) circle (4.4pt);
    \draw[black!40, thick] ($(#1,#2)+(-4.4pt,0)$) -- ($(#1,#2)+(4.4pt,0)$)
                           ($(#1,#2)+(0,-4.4pt)$) -- ($(#1,#2)+(0,4.4pt)$);}
  \def\tvmeter#1#2#3{%
    \node[right, font=\scriptsize, inner sep=1.5pt] at ($(#1,#2)+(0.24cm,0)$) {$M_{#3}$};
    \draw[thick, fill=white] ($(#1,#2)+(-0.24cm,-0.17cm)$) rectangle ($(#1,#2)+(0.24cm,0.17cm)$);
    \draw ($(#1,#2)+(-0.15cm,-0.08cm)$) arc (160:20:0.16cm);
    \draw[-{Stealth[length=2.2pt]}] ($(#1,#2)+(0,-0.1cm)$) -- ++(55:0.24cm);}

  \node[anchor=east, font=\scriptsize] at (-1.0,3) {$D_1$};
  \node[anchor=east, font=\scriptsize, tvZ] at (-1.0,2) {$Z$ check};
  \node[anchor=east, font=\scriptsize, tvX] at (-1.0,1) {$X$ check};
  \node[anchor=east, font=\scriptsize] at (-1.0,0) {$D_2$};
  \begin{scope}
    \draw[thick] (0,3) -- (8.2,3);
    \draw[thick] (0,0) -- (8.2,0);
    \draw[thin] (0,2) -- (7,2);
    \draw[thin] (0,1) -- (7,1);
    \node[left, font=\scriptsize] at (0,2) {$|0\rangle$};
    \node[left, font=\scriptsize] at (0,1) {$|+\rangle$};
    \tvcnotZ{1.4}{3}
    \tvcnotZ{2.5}{0}
    \tvcnotX{3.1}{3}
    \tvcnotX{4.2}{0}
    \tvother{4.2}{3}{3.9}
    \tvother{5.6}{0}{-0.9}
    \tvothertarg{5.6}{3}{3.9}
    \tvmeter{7}{2}{Z}
    \tvmeter{7}{1}{X}
    \tvothertarg{7}{0}{-0.9}
  \end{scope}
  \node[anchor=west, font=\small] at (-0.4,5.0) {\textbf{(a)}\; no delay};

  \begin{scope}[shift={(12,0)}]
    \draw[thick] (0,3) -- (8.8,3);
    \draw[thick] (0,0) -- (8.8,0);
    \draw[thin] (0,2) -- (7,2);
    \draw[thin] (0,1) -- (7,1);
    \node[left, font=\scriptsize] at (0,2) {$|0\rangle$};
    \node[left, font=\scriptsize] at (0,1) {$|+\rangle$};
    \tvcnotZ{2.5}{0}
    \tvcnotX{4.2}{0}
    \tvother{5.6}{0}{-0.9}
    \tvothertarg{7}{0}{-0.9}
    \tvcnotZ{3.4}{3}
    \tvcnotX{5.1}{3}
    \tvother{6.2}{3}{3.9}
    \tvothertarg{7.6}{3}{3.9}
    \tvmeter{7}{2}{Z}
    \tvmeter{7}{1}{X}
    \fill[tvZ!30] (1.4,3) circle (2.1pt);
    \draw[tvShift, thick, -{Stealth[length=4pt]}] (1.4,3.45) -- (3.4,3.45)
      node[midway, above, font=\scriptsize] {$\delta(D_1)$};
  \end{scope}
  \node[anchor=west, font=\small] at (11.6,5.0) {\textbf{(b)}\; delay on $D_1$};

  \draw[-{Implies}, double, double distance=1.6pt, thick] (9.0,1.5) -- (10.4,1.5);

\end{tikzpicture}}
  \caption{A delay reorders CNOTs at the checks but not at the data qubits.
  Two data qubits $D_1$ and $D_2$ share a $Z$ check (blue) and an $X$ check
  (orange); grey stubs are CNOTs to checks outside the picture.
  \textbf{(a)}~Without a delay, both checks couple to $D_1$ before $D_2$.
  \textbf{(b)}~A delay $\delta(D_1)$ shifts every gate on $D_1$ by the same
  amount. Each data qubit keeps its own gate order, but
  both checks now couple to $D_2$ first.}
  \label{fig:delay_cnot_order}
\end{figure}

All our circuits are built in two steps.
First, we fix a vortex-free schedule: an ordered sequence of CNOT layers, repeated in every round.
Second, we apply the delays of Definition~\ref{def:delayed_circuit}: every CNOT is shifted forward in time by the delay of its data qubit.
Since a delay shifts all gates of a data qubit by the same amount, each data qubit keeps the order of the vortex-free schedule.
A check, however, couples to its data qubits in order of increasing data-qubit delay, and the vortex-free order only breaks ties between equal delays (Fig.~\ref{fig:delay_cnot_order}).
Choosing a circuit therefore amounts to choosing, for each data qubit, the order in which it couples to its checks.

This order, of CNOTs on each data qubit, matters because of diagonal errors.
A data-qubit fault during the CNOT sequence is detected in the current round by checks that interact after the fault, but only in the next measurement by checks that interacted before it.
Its detector events therefore have the same spatial support as those of an inter-round fault, but may be split across different rounds.
This gives the detector pattern a spacetime slope.
If this slope opposes the temporal gradient induced by the vortex, it can form a shortcut through the sheared detector graph.

We use two kinds of orders:
\begin{enumerate}
  \item \emph{Fixed} ordering: the order is chosen without reference to the delays. We use it for two codes: the depth-7 schedule of Ref.~\cite{Bravyi_2024BB_codes} for the $[[144,12,12]]$ BB code, and orders found by a local search on the classical factor for the $[[900,36,10]]$ HGP code (Sec.~\ref{sec:hgp}).
  \item \emph{Delay-informed} ordering: each data qubit $q$ couples first to all of its $X$ checks and then to all of its $Z$ checks. Within each group, we lift the delay of every check $c$ to the branch nearest $\delta(q)$,
  \begin{equation}
    \tilde{\delta}_q(c) = \delta(c) + \operatorname{round}\bigl(\delta(q) - \delta(c)\bigr),
    \label{eq:lifted_delay}
  \end{equation}
  and the qubit couples to these checks in order of decreasing $\tilde{\delta}_q(c)$. If all lifted delays lie on the same side of $\delta(q)$, we keep a fixed order of the checks instead. The per-qubit orders are then packed greedily into layers. This ordering aligns the slope of diagonal errors with the temporal gradient of the vortex.
\end{enumerate}

The delay-informed ordering is made to mitigate diagonal errors. It couples each data qubit first to the checks that are measured latest, i.e., those with the largest lifted delay.
A fault on the qubit partway through this sequence is then detected in the current round by the earlier-measured checks, which couple after the fault, and only in the next round by the later-measured checks, which coupled before it.
Its detector events therefore step forward in time in the direction of increasing delay: along the temporal gradient of the vortex rather than against it, like the diagonals in Fig.~\ref{fig:toric_vortex}(b).
We have seen this rule to be effective in practice, but it does not guarantee that no shortcut remains (Sec.~\ref{sec:hgp}).

Without a vortex all delays vanish, and the delay-informed ordering reduces to a fixed order in which every data qubit couples to all of its $X$ checks first.
We state which ordering each code uses, and how we chose it, in Secs.~\ref{sec:hgp} and~\ref{sec:bb_vortex}.

\subsection{Noise model}

Throughout this paper we consider two noise models: a phenomenological noise model and a circuit-level noise model.

Our phenomenological noise model is slightly different from the ones usually used in the literature. Normally, phenomenological noise is applied once per syndrome-extraction round, to all data qubits at the same time step. In the time-vortex construction there is no global round: different checks are measured at different times, so there is no single moment between rounds at which to apply the noise. Instead, we define rounds locally for each qubit. Each data qubit gets a single-qubit depolarizing channel with probability $p$ once per round, right after its last two-qubit gate in that round. This keeps the defining property of phenomenological noise, one error opportunity per data qubit per round, and the noise follows the time-shifted schedule that defines the vortex. SPAM errors are treated normally: each syndrome measurement outcome is flipped with probability $q$.

For the circuit-level noise model, the lack of a global round causes no difficulty, because the noise is attached to individual operations rather than to rounds. After every CNOT we apply a two-qubit depolarizing channel with probability $p$ to the qubits it acts on. Each syndrome measurement is preceded and followed by a bit-flip (for $Z$-type checks) or phase-flip (for $X$-type checks) with probability $p$. These model measurement and reset errors respectively. Since we never group gates into parallel layers, we include no idling noise. This is a common simplification, and it leaves the circuit-level model independent of how the gates are packed in time.

\section{Hypergraph-product codes}
\label{sec:hgp}

Let $H_i\in\mathbb F_2^{r_i\times n_i}$ be the parity-check matrices of two
classical LDPC codes. Their hypergraph product (HGP) is the CSS code
\cite{TillichZemor2014}
\begin{equation}
 H_X=\left(I_{n_2}\otimes H_1\,\middle|\,H_2^T\otimes I_{r_1}\right),
 \qquad
 H_Z=\left(H_2\otimes I_{n_1}\,\middle|\,I_{r_2}\otimes H_1^T\right).
\end{equation}
Writing $V_i$ and $C_i$ for the bit and check vertices of the two classical
Tanner graphs, the data qubits occupy
$(V_1\times V_2)\cup(C_1\times C_2)$, while the $X$ and $Z$ checks occupy
$C_1\times V_2$ and $V_1\times C_2$, respectively.

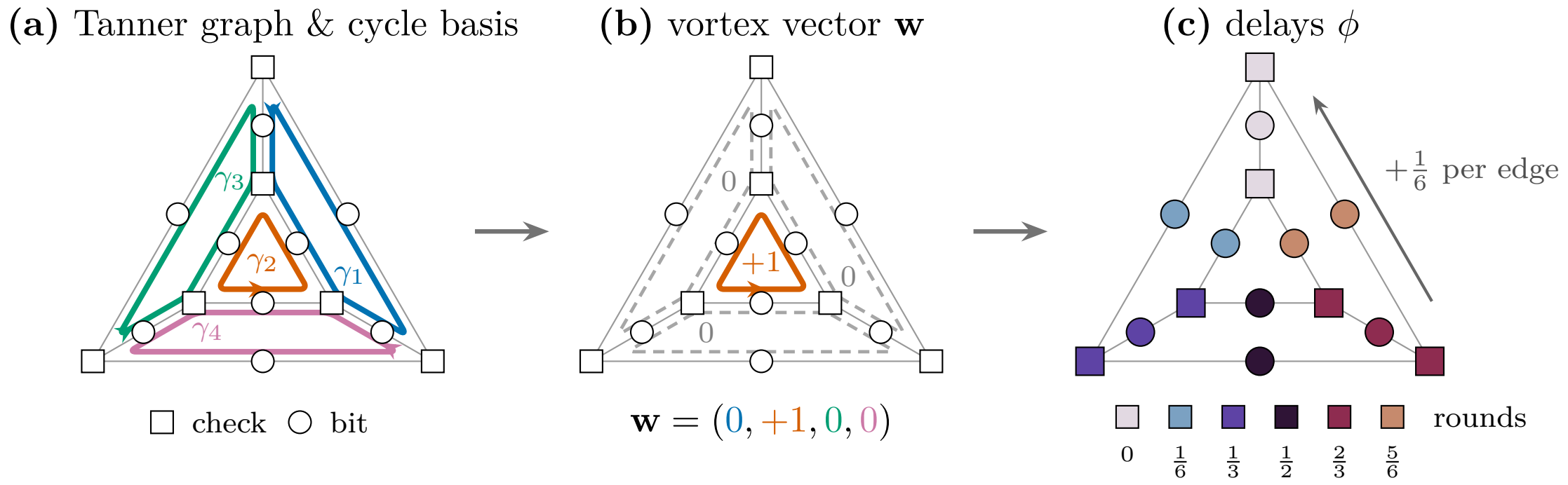
\begin{figure}[htb]
  \centering
\begin{tikzpicture}[
    x=1cm, y=1cm,
    check/.style={rectangle, draw=black, thin, minimum size=6pt, inner sep=0pt, fill=white},
    bit/.style={circle, draw=black, thin, minimum size=6pt, inner sep=0pt, fill=white},
    tedge/.style={black!40, thin},
    basis/.style={line width=1.5pt, rounded corners=2pt},
    orient/.style={postaction={decorate}, decoration={markings,
        mark=at position #1 with {\arrow{Stealth[length=5pt, width=4.5pt]}}}},
    orient/.default=0.5,
    zero/.style={black!35, line width=0.9pt, densely dashed, rounded corners=2pt},
    panelarrow/.style={-{Stealth[length=7pt]}, line width=1.2pt, black!55},
    title/.style={font=\small, anchor=base},
    lab/.style={font=\scriptsize, inner sep=1pt},
  ]
  \definecolor{g1}{HTML}{0072B2}
  \definecolor{g2}{HTML}{D55E00}
  \definecolor{g3}{HTML}{009E73}
  \definecolor{g4}{HTML}{CC79A7}
  \definecolor{d0}{HTML}{E2D9E2}
  \definecolor{d1}{HTML}{7BA1C2}
  \definecolor{d2}{HTML}{5E43A5}
  \definecolor{d3}{HTML}{2F1436}
  \definecolor{d4}{HTML}{8E2C50}
  \definecolor{d5}{HTML}{C68A6D}

  \def\Rout{1.85}
  \def\Rin{0.75}
  \def\prismcoords{%
    \coordinate (c0) at (90:\Rout);  \coordinate (c1) at (210:\Rout); \coordinate (c2) at (330:\Rout);
    \coordinate (c3) at (90:\Rin);   \coordinate (c4) at (210:\Rin);  \coordinate (c5) at (330:\Rin);
    \coordinate (b01) at ($(c0)!0.5!(c1)$); \coordinate (b12) at ($(c1)!0.5!(c2)$);
    \coordinate (b20) at ($(c2)!0.5!(c0)$); \coordinate (b34) at ($(c3)!0.5!(c4)$);
    \coordinate (b45) at ($(c4)!0.5!(c5)$); \coordinate (b53) at ($(c5)!0.5!(c3)$);
    \coordinate (b03) at ($(c0)!0.5!(c3)$); \coordinate (b14) at ($(c1)!0.5!(c4)$);
    \coordinate (b25) at ($(c2)!0.5!(c5)$);
  }
  \def\prismedges{%
    \draw[tedge] (c0) -- (c1) -- (c2) -- cycle (c3) -- (c4) -- (c5) -- cycle
                 (c0) -- (c3) (c1) -- (c4) (c2) -- (c5);
  }
  \def\prismnodes{%
    \foreach \b in {b01,b12,b20,b34,b45,b53,b03,b14,b25} \node[bit] at (\b) {};
    \foreach \c in {c0,c1,c2,c3,c4,c5} \node[check] at (\c) {};
  }
  \def\pathQc{(1.356,-0.679) -- (0.090,1.514) -- (0.090,0.774) -- (0.715,-0.309) -- cycle}  
  \def\pathIn{(0.000,0.490) -- (-0.424,-0.245) -- (0.424,-0.245) -- cycle}  
  \def\pathQa{(-0.090,1.514) -- (-1.356,-0.679) -- (-0.715,-0.309) -- (-0.090,0.774) -- cycle}  
  \def\pathQb{(-1.266,-0.835) -- (1.266,-0.835) -- (0.625,-0.465) -- (-0.625,-0.465) -- cycle}  
  \def\labQc{(0.822,-0.124)}
  \def\labIn{(0,0)}
  \def\labQa{(-0.304,0.773)}
  \def\labQb{(-0.518,-0.650)}

  \begin{scope}[shift={(0,0)}]
    \prismcoords
    \node[title] at (0,2.15) {\textbf{(a)} Tanner graph \& cycle basis};
    \prismedges
    \draw[basis, g1, orient] \pathQc;
    \draw[basis, g2, orient] \pathIn;
    \draw[basis, g3, orient] \pathQa;
    \draw[basis, g4, orient] \pathQb;
    \prismnodes
    \node[lab, g1] at \labQc {$\gamma_1$};
    \node[lab, g2] at \labIn {$\gamma_2$};
    \node[lab, g3] at \labQa {$\gamma_3$};
    \node[lab, g4] at \labQb {$\gamma_4$};
    \node[check] (lc) at (-0.95,-1.5) {};
    \node[font=\scriptsize, anchor=west] at ([xshift=1pt]lc.east) {check};
    \node[bit] (lb) at (0.35,-1.5) {};
    \node[font=\scriptsize, anchor=west] at ([xshift=1pt]lb.east) {bit};
  \end{scope}

  \draw[panelarrow] (2.0,0.3) -- (2.7,0.3);

  \begin{scope}[shift={(4.7,0)}]
    \prismcoords
    \node[title] at (0,2.15) {\textbf{(b)} vortex vector $\mathbf{w}$};
    \prismedges
    \draw[zero] \pathQc;
    \draw[zero] \pathQa;
    \draw[zero] \pathQb;
    \draw[basis, g2, orient] \pathIn;
    \prismnodes
    \node[lab, black!50] at \labQc {$0$};
    \node[lab, g2] at \labIn {$+1$};
    \node[lab, black!50] at \labQa {$0$};
    \node[lab, black!50] at \labQb {$0$};
    \node[font=\small] at (0,-1.5)
      {$\mathbf{w}=(\textcolor{g1}{0},\textcolor{g2}{+1},\textcolor{g3}{0},\textcolor{g4}{0})$};
  \end{scope}

  \draw[panelarrow] (6.7,0.3) -- (7.4,0.3);

  \begin{scope}[shift={(9.4,0)}, check/.append style={minimum size=7.5pt},
                bit/.append style={minimum size=7.5pt}]
    \prismcoords
    \node[title] at (0,2.15) {\textbf{(c)} delays $\phi$};
    \prismedges
    \node[bit, fill=d0] at (b03) {};
    \node[bit, fill=d2] at (b14) {};
    \node[bit, fill=d4] at (b25) {};
    \node[bit, fill=d1] at (b01) {};  \node[bit, fill=d1] at (b34) {};
    \node[bit, fill=d3] at (b12) {};  \node[bit, fill=d3] at (b45) {};
    \node[bit, fill=d5] at (b20) {};  \node[bit, fill=d5] at (b53) {};
    \node[check, fill=d0] at (c0) {}; \node[check, fill=d0] at (c3) {};
    \node[check, fill=d2] at (c1) {}; \node[check, fill=d2] at (c4) {};
    \node[check, fill=d4] at (c2) {}; \node[check, fill=d4] at (c5) {};
    \draw[-{Stealth[length=5pt]}, black!60, line width=0.8pt]
      ($(c2)!0.15!(c0)+(30:0.3)$) -- ($(c2)!0.85!(c0)+(30:0.3)$);
    \node[font=\scriptsize, black!70, anchor=south west, align=left, inner sep=1pt]
      at ($(c2)!0.5!(c0)+(30:0.38)$) {$+\tfrac16$ per edge};
    \foreach \k/\lab in {0/0, 1/\frac16, 2/\frac13, 3/\frac12, 4/\frac23, 5/\frac56} {
      \node[rectangle, draw=black, thin, minimum size=6pt, inner sep=0pt, fill=d\k]
        (s\k) at ({-1.25+0.5*\k},-1.45) {};
      \node[font=\tiny, anchor=north] at ([yshift=-1pt]s\k.south) {$\lab$};
    }
    \node[font=\scriptsize, anchor=west] at (1.5,-1.45) {rounds};
  \end{scope}
\end{tikzpicture}
  \caption{Adding a time vortex to a classical code, illustrated on the
  $[9,4,3]$ cycle code of the triangular prism graph: bits are the 9 edges
  of the prism and checks are its 6 vertices.
  \textbf{(a)}~The Tanner graph has $18$ edges and $15$ nodes, so its cycle
  space has dimension $18-15+1=4$. We use the four inner faces as a basis:
  the three squares $\gamma_1,\gamma_3,\gamma_4$ and the inner triangle
  $\gamma_2$, all oriented counter-clockwise. The outer triangle is
  $\gamma_1+\gamma_2+\gamma_3+\gamma_4$.
  \textbf{(b)}~A vortex is an integer winding for each basis cycle. We choose
  $\mathbf w=(0,1,0,0)$: one unit of winding around the inner triangle and
  none around the squares. The outer triangle then also winds once.
  \textbf{(c)}~A delay $\phi:V\cup C\to\mathbb R/\mathbb Z$ with these windings.
  Here $\phi$ is the angle around the prism axis, in units of a full turn:
  it grows by $\tfrac16$ of a round per Tanner edge along each triangle
  and is constant along the spokes. The weight-3 codewords are exactly the
  two triangles. Each now winds once, so an undetectable logical error along
  either one also needs a measurement fault. The squares have zero winding
  and weight $4$. The circuit distance therefore rises from $3$ to $4$,
  under both phenomenological and circuit-level noise.}
  \label{fig:classical_vortex}
\end{figure}

A time vortex can be defined directly on a classical Tanner graph. We assign
an integer winding to each element of a cycle basis and construct a
circle-valued delay $\phi:V\cup C\rightarrow\mathbb R/\mathbb Z$ with the
prescribed winding (Fig.~\ref{fig:classical_vortex}). We choose $\phi$ with a
linear program over the delay differences along the Tanner edges: their sum
around each basis cycle equals its winding, and the largest absolute
difference is minimized, so that $\phi$ varies as slowly as possible. This shears the detector graph without changing the
parity checks. Whenever every minimum undetectable fault path has non-zero
holonomy, closing the path in time requires additional measurement faults and
the classical circuit distance increases. Bounded-degree, positive-rate LDPC
codes have an extensive Tanner-graph cycle space, providing many vortex
classes over which to optimize.

This is the spacetime analogue of the fiber-bundle construction
\cite{HastingsHaahODonnell2021}: the Tanner graph is the base and periodic
syndrome time is a circle fiber. Delay differences along Tanner edges
translate this fiber. Such translations can be gauged away locally, but
their sum around a cycle, the vortex winding, is a gauge-invariant
monodromy. Thus the circuit remains locally a product while its global twist
lengthens logical paths. In contrast to a fiber-bundle code, which twists the
boundary maps of a static code, here the parity checks are unchanged and the
twist is implemented by the measurement schedule.

For the HGP code we choose vortex delays $\phi_1$ and $\phi_2$ on the two
classical factors and assign
\begin{equation}
 \delta(u_1,u_2)=\phi_1(u_1)+\phi_2(u_2)\pmod 1 .
\end{equation}
The two families of product logical operators inherit holonomies from the two
factors. Vortexing both factors can therefore lift low-weight representatives
in both logical sectors and increase the minimum circuit distance.

\paragraph{Circuit schedule.}
The CNOT order of Sec.~\ref{sec:circuit-level-noise} leaves the vortex
unchanged and only affects how faults propagate within the circuit. Since hook
errors do not reduce the circuit distance of standard HGP syndrome
extraction~\cite{GiannisisManesClaes2025}, the order only needs to keep
diagonal errors from bypassing the vortex.

\begin{figure}[htb]
  \centering
  \begin{tikzpicture}
    \node[inner sep=0pt] (panel-a)
      {\includegraphics[height=0.5\linewidth]{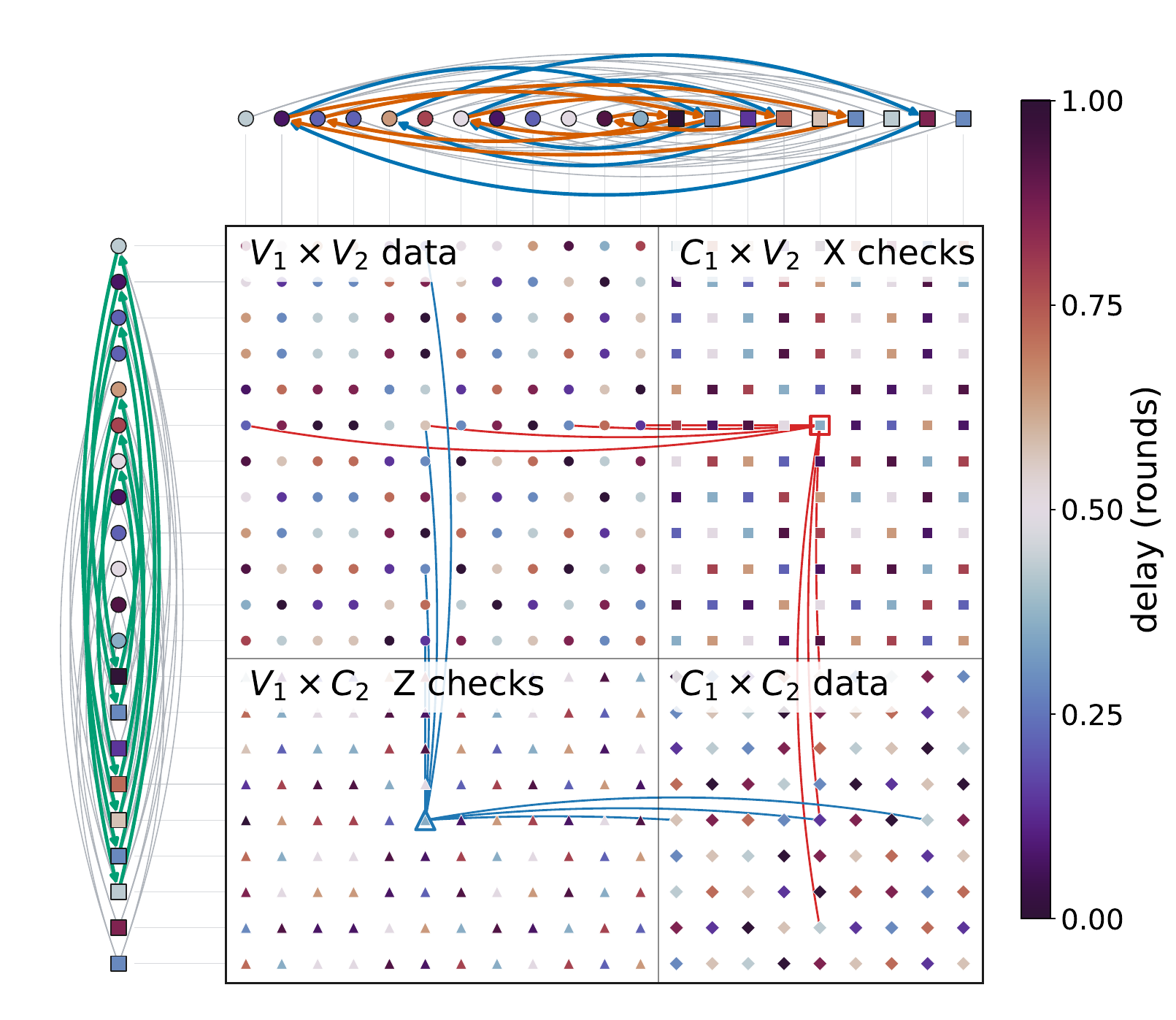}};
    \node[anchor=north west, inner sep=2pt, fill=white, fill opacity=0.8,
      text opacity=1, font=\normalsize\bfseries] at (panel-a.north west) {(a)};
  \end{tikzpicture}\hfill
  \begin{tikzpicture}[baseline={([yshift=0.03\linewidth]current bounding box.south)}]
    \node[inner sep=0pt] (panel-b)
      {\includegraphics[height=0.5\linewidth]{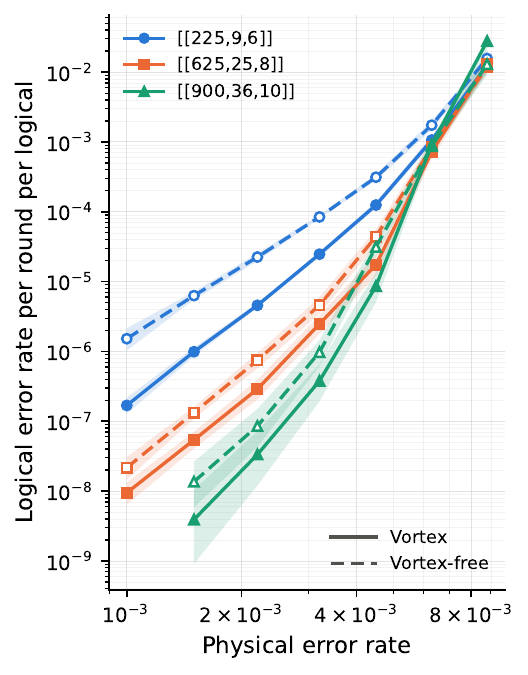}};
    \node[anchor=north west, inner sep=2pt, fill=white, fill opacity=0.8,
      text opacity=1, font=\normalsize\bfseries]
      at ([yshift=0.03\linewidth]panel-b.north west) {(b)};
  \end{tikzpicture}
  \caption{
  \textbf{(a)} Vortexed HGP construction for two identical classical
  factors. The three Tanner cycles carrying nonzero winding are divided
  between the top and left drawings for clarity, while both factors use the
  full vortex vector. The quantum code illustrated in the center contains the two data-qubit sectors
  (circles and diamonds) and the $X$- and $Z$-check sectors (squares and
  triangles). Color denotes delay modulo one round. Red and blue lines show
  representative $X$ and $Z$ checks. \textbf{(b)} Logical error rate
  per noisy syndrome-extraction round and per logical qubit, for a memory experiment with circuit-level noise decoded with the telescoping decoder~\cite{BhardwajEtAl2026Mitten}.
  Each shot contains $d$ noisy extraction rounds, bracketed by initial
  and final noiseless rounds, and fails if any of the $k$ logical
  observables is decoded incorrectly.
  Shaded regions show logical error rates whose likelihood is within a factor of $10^3$ of the maximum-likelihood estimate~\cite{QCSE37267}.
  }
  \label{fig:hgp_vortex_product}
\end{figure}

As an example, we use the $[[225,9,6]]$ HGP code studied in
Ref.~\cite{KangEtAl2025QUITS}, obtained by taking the hypergraph product of the
same $[12,3,6]$ $(3,4)$-regular classical code with itself. On each factor,
we add vortices on the cycles illustrated in Fig.~\ref{fig:hgp_vortex_product}(a).
Under circuit-level noise, the vortices increase the numerically
verified circuit distance from $6$ to $7$.
We found this configuration by
randomly sampling vortex assignments on the classical factor and stopping at
the first one that increased its circuit-level distance. We then verified the
increase for the resulting quantum product code.
We also measure a significant reduction in the logical error rate in a memory experiment when the vortices are added (Fig.~\ref{fig:hgp_vortex_product}b).
We use the telescoping decoder from Ref.~\cite{BhardwajEtAl2026Mitten}.

The same procedure applies to the larger codes of Ref.~\cite{KangEtAl2025QUITS};
the results are summarized in Table~\ref{tab:hgp_results}, and the logical error rate is presented in Fig.~\ref{fig:hgp_vortex_product}b.
For the $[[225,9,6]]$ and $[[625,25,8]]$ codes, we use the delay-informed CNOT ordering of Sec.~\ref{sec:circuit-level-noise} under which we find no logical fault lighter than the phenomenological distance.
For the $[[900,36,10]]$ code this ordering admits a weight-10 logical fault, so we use a fixed ordering, found by a local search on the classical factor, that removes it.
The search optimizes, for each bit of the classical factor, the order in which it couples to its checks.
In the product code, every data qubit in $V_1\times V_2$ inherits these orders: it couples first to its $X$ checks, in the order of its bit in the first factor, and then to its $Z$ checks, in the order of its bit in the second factor.
Data qubits in $C_1\times C_2$ use a fixed order.
The vortex-free baselines of all three codes use the delay-informed ordering, which without a vortex is a fixed order with all $X$ checks first.

\begin{table}[htb]
  \centering
  \begin{tabular}{lcccc}
    \hline
    Code & $d$ (baseline) & $d$ (phen.) & $d$ (circuit) & Raise \\
    \hline
    $[[225,9,6]]$   & 6  & 7  & 7  & $+1$ \\
    $[[625,25,8]]$  & 8  & 9  & $\le$ 9  & $+1$ \\
    $[[900,36,10]]$ & 10 & 11 & $\le$ 11 & $+1$ \\
    \hline
  \end{tabular}
  \caption{Distance raises for HGP codes of the
  $(3,4)$-regular classical codes provided by the QUITS
  package~\cite{KangEtAl2025QUITS}. The same vortex configuration is applied to
  both factors. Distances
  are equal in the $X$ and $Z$ bases. The baseline distance equals the code
  distance $d$ under both noise models.
  The symbol $\le$ marks upper bounds, where the mixed-integer program (MIP) did not converge. We believe they are tight.
  }
  \label{tab:hgp_results}
\end{table}

\section{Bivariate Bicycle codes}
\label{sec:bb}

Bivariate bicycle (BB) codes are usually defined algebraically, over the group algebra $\mathbb{F}_2[\mathbb{Z}_l \times \mathbb{Z}_m]$~\cite{kovalev2013bicycle_codes,Bravyi_2024BB_codes}. It is known, however, that they are local on a $4$-dimensional torus~\cite{kovalev2013bicycle_codes,arnault2025_2bga_boundaries,jacoby2026stairwaycodes}\footnote{This generalizes to any abelian two-block group algebra code, with lattice dimension being $w{-}2$, where $w$ is the stabilizer weight of the code.}. We therefore describe BB codes directly as a local code on the high-dimensional torus, providing a geometric framework in which time vortices can be introduced naturally.

\begin{definition}[BB code on a 4-torus]
  \label{def:bb_torus}
  Let $\Lambda \subset \mathbb{Z}^4$ be a full-rank sublattice, spanned by the rows $p_1,\dots,p_4$ of a periodicity matrix $P \in \mathbb{Z}^{4\times 4}$, and let $j_1,\dots,j_4$ be the unit vectors of $\mathbb{Z}^4$. The torus $T = \mathbb{Z}^4/\Lambda$ has $|\det P|$ cells. Each cell $u \in T$ holds two data qubits, $L_u$ and $R_u$, and two checks,
  \begin{align*}
    X_u &= X(L_u)\,X(L_{u+j_2})\,X(L_{u+j_4})\;X(R_u)\,X(R_{u+j_1})\,X(R_{u+j_3}), \\
    Z_u &= Z(L_u)\,Z(L_{u-j_1})\,Z(L_{u-j_3})\;Z(R_u)\,Z(R_{u-j_2})\,Z(R_{u-j_4}).
  \end{align*}
  We require $0, j_2, j_4$ to be pairwise distinct modulo $\Lambda$, and likewise $0, j_1, j_3$, so that every check has weight $6$. We denote this code by $\mathcal{C}(\Lambda)$; it has $n = 2|\det P|$ physical qubits.
\end{definition}

The checks commute: $X_u$ and $Z_v$ overlap on $L$-qubits once for every pair $a \in \{0, j_2, j_4\}$, $b \in \{0, j_1, j_3\}$ with $a + b \equiv v - u$, and on $R$-qubits once for every such pair as well. The overlap is therefore always even. So every check is a local operator on $T$: it touches its own cell and the cells reached by one step along $j_1,\dots,j_4$, while all the long-range structure of the code is in the boundary conditions $\Lambda$.

The definition reproduces every BB code of practical interest. Recall that a BB code over a finite abelian group $G$ is given by $H_X = (A \,|\, B)$ and $H_Z = (B^T \,|\, A^T)$, with $A, B \in \mathbb{F}_2[G]$ trinomials~\cite{Bravyi_2024BB_codes}. Multiplying $A$ or $B$ by a monomial yields an equivalent code (it only relabels checks and qubits), so we may assume $A = 1 + \alpha_1 + \alpha_2$ and $B = 1 + \beta_1 + \beta_2$.

\begin{proposition}
  \label{prop:bb_torus}
  Let $\varphi : \mathbb{Z}^4 \to G$ be the group homomorphism $j_1 \mapsto \beta_1$, $j_2 \mapsto \alpha_1$, $j_3 \mapsto \beta_2$, $j_4 \mapsto \alpha_2$, and let $\Lambda = \ker \varphi$.
  \begin{enumerate}
    \item If $\alpha_1, \alpha_2, \beta_1, \beta_2$ generate $G$ (equivalently, the Tanner graph is connected), then $\varphi$ induces an isomorphism $\mathbb{Z}^4/\Lambda \cong G$, and the BB code coincides with $\mathcal{C}(\Lambda)$ under the relabeling $u \mapsto \varphi(u)$.
    \item Otherwise, the BB code is a disjoint union of $[G : \operatorname{im}\varphi]$ copies of $\mathcal{C}(\Lambda)$.
    \item Conversely, $\mathcal{C}(\Lambda)$ is the two-block group algebra code over the abelian group $\mathbb{Z}^4/\Lambda$ with $A = 1 + j_2 + j_4$ and $B = 1 + j_1 + j_3$. It is a BB code, i.e.\ $\mathbb{Z}^4/\Lambda \cong \mathbb{Z}_l \times \mathbb{Z}_m$ for some $l, m$, if and only if the $2\times 2$ minors of $P$ have greatest common divisor $1$.
  \end{enumerate}
\end{proposition}

\begin{proof}
  In the group-algebra picture, $X$-check $g$ acts on $L_{g\alpha}$ for $\alpha \in \operatorname{supp} A$ and on $R_{g\beta}$ for $\beta \in \operatorname{supp} B$, and $Z$-check $g$ acts on $L_{g\beta^{-1}}$ and $R_{g\alpha^{-1}}$. These are exactly the supports in Definition~\ref{def:bb_torus}, pushed forward by $\varphi$. Every check therefore connects only elements of one coset of $H = \operatorname{im}\varphi$. Each coset is a translate of $H \cong \mathbb{Z}^4/\Lambda$ (first isomorphism theorem), which proves (1) and (2). For (3), the Smith normal form of $P$ gives $\mathbb{Z}^4/\Lambda \cong \bigoplus_{i=1}^4 \mathbb{Z}_{d_i}$ with $d_1 \mid d_2 \mid d_3 \mid d_4$. This group is generated by two elements if and only if $d_1 = d_2 = 1$, and $d_1 d_2$ is the greatest common divisor of the $2\times 2$ minors of $P$.
\end{proof}

In particular, all BB codes considered in this work are connected, so for them Definition~\ref{def:bb_torus} is an equivalent definition. A disconnected BB code is just several copies of a smaller code, which is never used in practice. Part (3) shows that the torus picture is slightly more general: lattices whose quotient needs three or four generators give abelian two-block codes that are not bivariate.

\begin{figure}
    \centering
    \def\svgwidth{\linewidth}
    {\small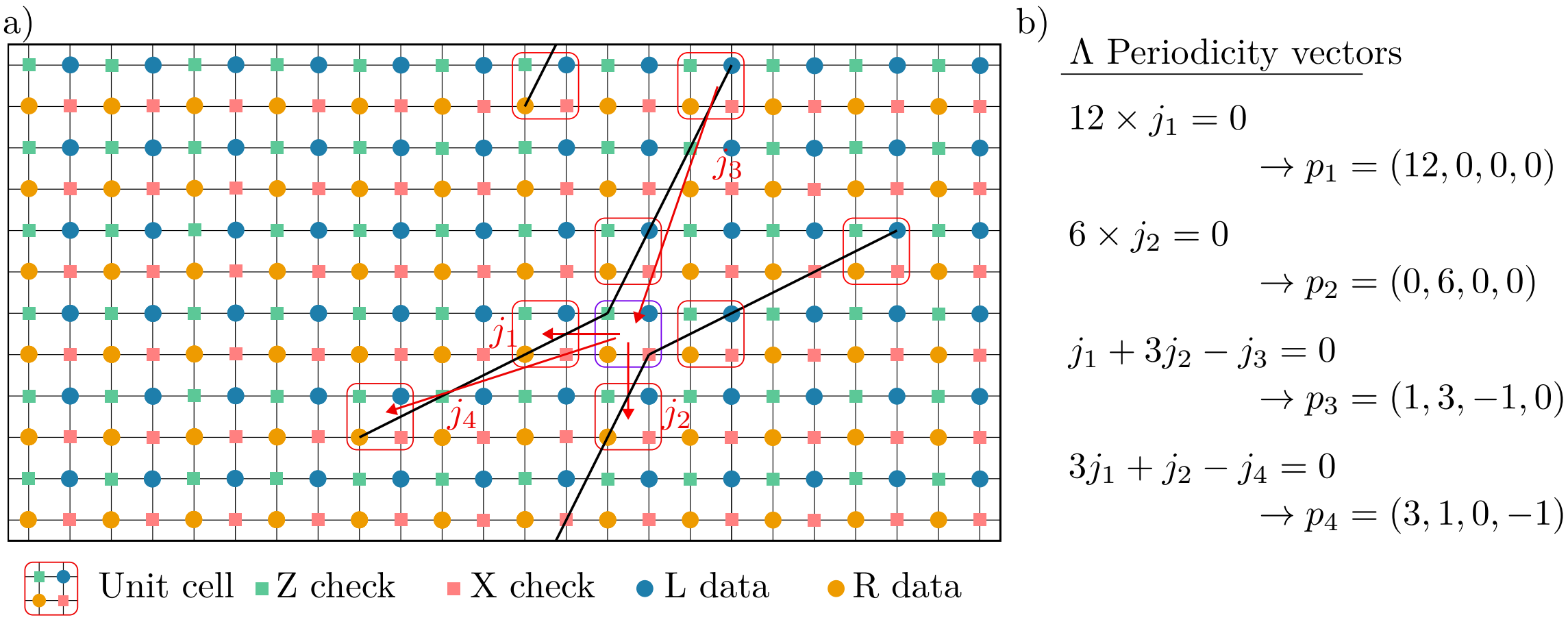}
    \caption{a) Example of converting the ``gross code''~\cite{Bravyi_2024BB_codes} into a local code on a $D$-dimensional torus. In this case, $D=w-2=4$, thus there are four basis vectors $j_1, \dots, j_4$. 
    The figure displays the code's Tanner graph; for visual clarity, only four long-range connections are shown. 
    One cell is highlighted in purple and its eight neighboring cells are highlighted in red. Four unit vectors are indicated by red arrows.
    b) The periodicity vectors $p_1,\dots, p_4$ of the generating sublattice $\Lambda$. 
    These vectors are associated to combinations of unit vectors which are identified as summing to zero. Reprinted from Ref.~\cite{jacoby2026stairwaycodes}.
    }
    \label{fig:2bga}
\end{figure}

To illustrate this geometrical framework, we consider the $[[144,12,12]]$ gross code~\cite{Bravyi_2024BB_codes} as an example.
In Fig.~\ref{fig:2bga}a, one unit cell is outlined in purple, and its $8$ neighboring cells are outlined in red. 
Each unit cell is composed of two data qubits (blue and orange circles) and two stabilizer generators (green and red squares).
The periodicity of this sublattice $\Lambda$ is defined by the connections of the stabilizer code, as shown in Fig.~\ref{fig:2bga}b. 
These vectors represent translations that map the lattice onto itself.

\subsection{Adding time vortices to Bivariate Bicycle codes}
\label{sec:bb_vortex}

We add a vortex to a BB code by choosing a vortex vector $w \in \mathbb{Z}^4$ and setting $\tau = P^{-1} w$. For a cell represented by $u \in \mathbb{Z}^4$, we assign its data qubits the delay $\delta(u) = \tau \cdot u$, measured in rounds and taken modulo one round. Each check receives the mean delay of its data qubits, after lifting each to the non-modular value nearest $\tau \cdot u$.

Translating by a period $p_i$ changes the delay by $\tau \cdot p_i = w_i$. Thus, the integer entries of $w$ ensure that the delay is single-valued modulo one round on the torus: different representatives of the same cell give the same delay phase.

A unit step along $j_i$ changes the unwrapped delay by $\tau_i$, so the maximum absolute delay difference between neighboring cells along the four lattice directions is
\begin{equation}
  \Delta \tau = \max_{i=1,\dots,4} |\tau \cdot j_i| = \max_{i=1,\dots,4} |\tau_i| \;.
\end{equation}
Keeping $\Delta\tau$ small ensures that the circuit is \emph{locally} similar to the original one. In practice, we observe good results even for vortices with $\Delta\tau$ close to half a round.

\begin{figure}[htb]
  \centering
  \includegraphics[width=0.7\linewidth]{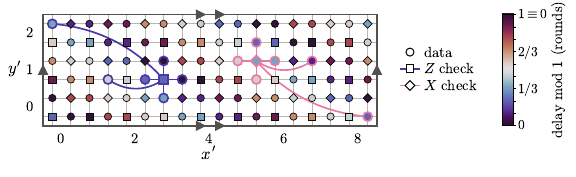}
  \caption{Tanner graph of the $[[54,8,6]]$ BB code on a $9\times 3$
  torus, colored by the delay function $\delta$ of the time vortex
  $w=(-2,-1,-2,-2)$. Circles are data qubits, squares are $Z$ checks and
  diamonds are $X$ checks. Gray lines are the nearest-neighbor Tanner graph
  edges; the long-range edges are drawn only for one $Z$ check (purple) and one
  $X$ check (pink), whose full six-qubit supports are highlighted. Arrows on
  the boundary mark the periodic identification of the torus. The color map is
  cyclic, so the vortex appears as the delay winding twice along $x'$ and once
  along $y'$.
  }
  \label{fig:bb_tanner_vortex}
\end{figure}

We note that the 4-dimensional representation is not needed to define the vortex: the same delay can be drawn on the usual ``flattened'' 2-dimensional torus of the code, where it appears as a color gradient (Fig.~\ref{fig:bb_tanner_vortex}).
In that picture, however, the delay must also vary slowly along the long-range Tanner edges, which the 2D drawing does not make apparent.
The 4D representation makes this locality manifest, and it also explains how the vortex raises the distance (Sec.~\ref{sec:bb-holonomy}).

\subsection{Results}

\begin{table}[t]
  \centering
  \begin{minipage}[b]{0.60\textwidth}
  \centering
  \begingroup
  \footnotesize
  \setlength{\tabcolsep}{3pt}
  \begin{tabular}{lcccc}
    \hline
    Code & Best vortex $w$ & \shortstack{$d$\\(baseline)} & \shortstack{$d$\\(vortex)} & Raise \\
    \hline
    $[[54,8,6]]$  & $(-2,-1,-2,-2)$ & 6 & 7  & $+1$ \\
    $[[62,10,6]]$ & $(-7,-3,-4,-5)$ & 6 & 7  & $+1$ \\
    $[[72,12,6]]$ & $(-2,-2,-1,-2)$ & 6 & 7  & $+1$ \\
    $[[70,6,8]]$  & $(-5,-4,-1,-4)$ & 8 & 10 & $+2$ \\
    $[[72,8,8]]$  & $(-1,-3,-1,-2)$ & 8 & 9  & $+1$ \\
    $[[84,6,10]]$  & $(-2,-2,-3,-2)$ & 10 & 12 & $+2$ \\
    $[[108,8,10]]$ & $(-4,-3,-2,-4)$ & 10 & 13 & $+3$ \\
    $[[112,6,12]]$ & $(-4,-1,0,-2)$  & 12 & 14 & $+2$ \\
    $[[144,12,12]]$ & $(-1,-2,-1,-1)$ & 12 & $\le 13$ & $\le +1$ \\
    \hline
  \end{tabular}
  \endgroup
  \par\vspace{45pt} 
  \end{minipage}\hfill
  \begin{minipage}[b]{0.38\textwidth}
    \centering
    \includegraphics[width=\linewidth]{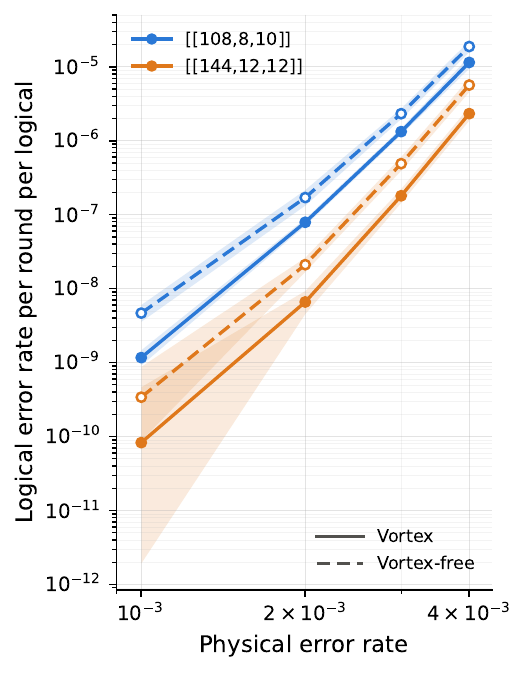}
    \par\vspace{0pt}
  \end{minipage}
  \par\nointerlineskip
  \begin{minipage}[t]{0.60\textwidth}
  \vspace{0pt}
  \caption{Proven distance raises for BB codes under phenomenological noise.
  For each code only the best
  vortex configuration is shown. Entries without an inequality are exact. 
  Some of the codes we tried yielded no distance increase; the full list appears in Appendix~\ref{sec:full_BB_list}.
  }
  \label{tab:bb_results}
  \end{minipage}\hfill
  \begin{minipage}[t]{0.38\textwidth}
    \vspace{0pt}
    \captionof{figure}{Logical error rate per round per logical for the
    $[[108,8,10]]$ and $[[144,12,12]]$ BB codes, with and without a time vortex. We are running $d$ rounds, under circuit-level noise and using the telescoping decoder. }
    \label{fig:bb_vortex_ler}
  \end{minipage}
\end{table}

In this section we present the results of our search for time vortices that increase the distance of Bivariate Bicycle codes. The results are summarized in Table~\ref{tab:bb_results}.

We started from the codes presented in Ref.~\cite{symons2026sequencesbivariatebicyclecodes} and searched for time vortices that increase the distance of the code under phenomenological noise.
Two vortex vectors $w$ and $w'$ give the same delay modulo one round on every cell, and hence the same bulk circuit, exactly when $w' - w \in P\,\mathbb{Z}^4$.
These \emph{vortex classes} form a group of order $|\det P| = n/2$.
We tried every class, identifying $w$ with $-w$ (the time-reversed twist), and represented each class by the lift with the smallest $\Delta\tau$.
The search was performed by solving a mixed-integer programming (MIP) problem that finds a minimum-weight undetectable fault set that flips a logical observable.
Since we wanted a proven increase, we limited ourselves to baseline distances up to 12, as solving the MIP problem for larger distances was too resource-intensive.
All phenomenological results for BB codes, including the compilation test of Table~\ref{tab:bb_codes}, use the delay-informed ordering of Sec.~\ref{sec:circuit-level-noise}.

Unlike HGP codes, BB codes have no guarantee that hook errors leave the circuit distance intact, so their CNOT ordering must handle both hook errors and diagonal errors.
For circuit-level distance, we did not find any vortices that maintained the phenomenological distance increase.
Every CNOT order we tried either introduced a distance-lowering hook error or diagonal errors that allowed a shortcut through the sheared detector graph.
However, we did find that some vortices presented an improvement in the logical error rate.

This can be seen in Fig.~\ref{fig:bb_vortex_ler}, where we show the logical error rate of the $[[108,8,10]]$ and $[[144,12,12]]$ codes with and without a time vortex. The time vortex improves the logical error rate of both codes, but it seems that the improvement is quite constant across the range of physical error rates, hinting that the circuit-level distance is not increased. We conjecture that the improvement can be explained by the reduced number of minimum-weight logical representatives.

For the $[[108,8,10]]$ code we use the delay-informed ordering of Sec.~\ref{sec:circuit-level-noise}; for the $[[144,12,12]]$ code we use a fixed ordering: the depth-7 schedule of Ref.~\cite{Bravyi_2024BB_codes}, applied before the delays.
Its vortex-free schedule is the only one in this work in which $X$- and $Z$-check CNOTs share time steps, and in which a data qubit does not couple to all of its $X$ checks before its $Z$ checks within a round.
For both codes, the vortex-free reference in Fig.~\ref{fig:bb_vortex_ler} is the depth-7 schedule of Ref.~\cite{Bravyi_2024BB_codes}.
Since no ordering preserved the distance gain, for each code we compared several orderings and chose the one with the lowest logical error rate under circuit-level noise.
Decoding was done using the telescoping decoder from Ref.~\cite{BhardwajEtAl2026Mitten}.

To diagnose the mechanism behind the circuit-level reduction, we computed the distance under two restricted noise models, each isolating one of the two effects described in Sec.~\ref{sec:circuit-level-noise}.
In the first, mid-circuit faults occur only on the ancilla qubits, so that hook errors are the only correlated faults; in the second, they occur only on the data qubits, leaving only diagonal errors.
Neither model retained the phenomenological distance increase.
The reduction therefore does not stem from a single mechanism: hook errors and diagonal errors are each sufficient on their own to remove the gain, so a CNOT ordering would have to suppress both at once.

\subsection{Distance increase as holonomy on the logical} \label{sec:bb-holonomy}

Under phenomenological noise, a time vortex can obstruct a logical fault pattern by forcing it to accumulate a nonzero time shift around a closed spatial cycle. Unlike a toric-code logical, a BB logical is a set of qubits rather than a loop; the code is not matchable. The relevant cycles instead arise from the checks that constrain the timing of faults on its support.

Consider a fixed $X$-type logical representative with support $S$ and the $Z$ checks that detect $X$ faults. Since each $Z$ check commutes with the logical, it intersects $S$ in an even number of qubits. We define the \emph{logical support graph} of the representative as the multigraph whose vertices are the qubits of $S$, with an edge between every pair of qubits of $S$ that share a $Z$ check, one for each such check. Distinct checks thus give distinct, possibly parallel, edges. For a $Z$-type logical, the roles of $X$ and $Z$ checks are exchanged.

\begin{figure}[htb]
  \centering
  \includegraphics[width=\linewidth]{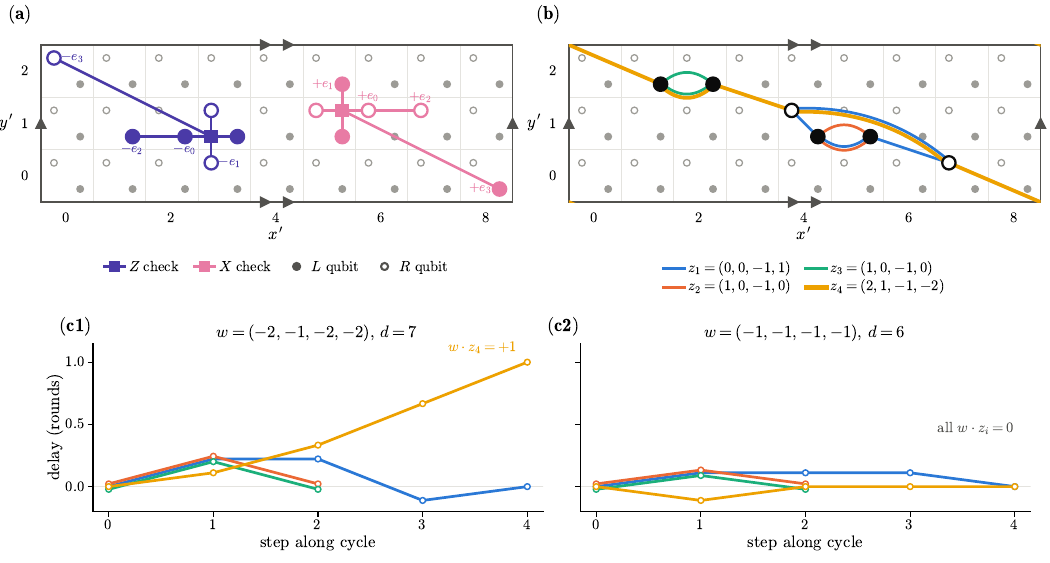}
  \caption{A time vortex creates a nonzero cycle holonomy for a minimum-weight
  $X$ logical of the $[[54,8,6]]$ BB code, shown on a sheared $9\times 3$ torus. Filled (open)
  circles are $L$ ($R$) data qubits.
  \textbf{(a)}~One $Z$ check and one $X$ check. Each acts on the two qubits of
  its own cell and on one qubit along each of the four lattice directions
  $\pm j_i$ of the $4$D lattice.
  \textbf{(b)}~Support graph of a weight-$6$ $X$ logical: its support qubits
  (black), with an edge for each $Z$ check shared by the two qubits. The four
  colored paths form a basis of its cycles, with windings
  $z_i \in \mathbb{Z}^4$. 
  Parallel edges correspond to distinct checks; cycles $z_2$ and $z_3$ have
  no net winding in the $2$D drawing despite their nonzero $4$D windings.
  \textbf{(c)}~Unwrapped time delay accumulated around each basis cycle. Its value at
  the end of the cycle is the holonomy $w \cdot z_i$. We show two example
  vortices, one that increases the distance and one that does not.
  \textbf{(c1)}~Under $w = (-2,-1,-2,-2)$, cycle $z_4$ picks up a holonomy of
  $+1$, illustrating a one-round mismatch for this representative. The
  code's distance $7$ under phenomenological noise is established separately
  by the exact distance calculation.
  \textbf{(c2)}~Under $w = (-1,-1,-1,-1)$, every holonomy is $0$ and the
  code's distance under the same noise model stays at $6$.}
  \label{fig:bb_holonomy}
\end{figure}

Fig.~\ref{fig:bb_holonomy}b shows an example of a logical support graph for a weight-$6$ $X$ logical of the $[[54,8,6]]$ BB code.

Each oriented edge $e$ carries a displacement $r_e$ $\in \mathbb{Z}^4$: the difference between the cell positions of its endpoints within the local check, before imposing periodic boundary conditions. 
Following a closed cycle $C$ returns to the same qubit on the torus, but we can also count the displacement as if the lattice was infinite. The total displacement would be a periodicity vector of the 4D torus,
\begin{equation}
  \sigma_C = \sum_{e \in C} r_e
  = \sum_{a=1}^{4} (z_C)_a p_a
  = P^T z_C, \qquad z_C \in \mathbb{Z}^4.
\end{equation}
The vector $z_C$ is the \emph{winding} of the cycle: its components count the net number of traversals of each fundamental period. With $\tau = P^{-1}w$, the unwrapped delay accumulated around the cycle is its \emph{holonomy},
\begin{equation}
  h_C = \sum_{e \in C} \tau \cdot r_e
      = \tau \cdot \sigma_C = w \cdot z_C.
\end{equation}
Although the delay phase closes modulo one round, the unwrapped delay can return $h_C$ whole rounds out of sync. Since displacements and holonomies add along cycles, it suffices to examine a cycle basis of the graph.

The obstruction comes from accumulated delay.
For several data faults paired by detecting checks to not trigger any check, they must form a cycle on the logical support graph.
Following these local timing constraints around a cycle with nonzero holonomy returns to the starting qubit in a different round. 

This means that errors on each data qubit of the original logical operator cannot cancel out all checks on a single round, and requires a measurement fault, which raises the fault-distance of the code.
Consequently, if every cycle of a minimum-weight logical representative has zero holonomy, that representative survives at its original weight.

This provides an intuitive explanation of the observed distance increases under phenomenological noise. We note that for this condition to be sufficient for weight increase, it must hold for every minimum-weight logical representative of the code, across all logical classes and both $X$ and $Z$ bases.

Figure~\ref{fig:bb_holonomy} illustrates the mechanism for a weight-$6$ $X$ logical of the $[[54,8,6]]$ BB code. Under $w=(-2,-1,-2,-2)$, the fourth basis cycle has holonomy $+1$, exposing a one-round mismatch. Under $w=(-1,-1,-1,-1)$, all four basis holonomies vanish, so these cycles impose no such mismatch. The $4$D geometry is essential: the cycles with $z_2=z_3=(1,0,-1,0)$ have no net winding in the displayed $2$D torus, yet wind nontrivially in $4$D and can pair nontrivially with other vortex vectors.

This picture also raises an interesting question: can we multiply the vortex vector by a constant to increase the holonomy of all cycles and thus increase the distance further? The answer is mostly negative: multiplying the vortex vector by a constant increases the delay gradient $\Delta \tau$ by the same constant. For most of the code instances analyzed here, this gradient modified the local order of the gates in the syndrome extraction circuit such that the circuit no longer generates valid deterministic detectors.

We again note that circuit-level faults can introduce additional ways to bypass the timing mismatch, so this picture alone does not establish a circuit-level distance increase.

\section{Discussion and conclusion}
\label{sec:conclusion}

We have shown that time vortices can be used to increase the distance of both HGP and BB codes.
We have provided a general framework for constructing time vortices on these codes, likely raising the circuit-level distance of all three HGP codes we studied by one, and the phenomenological distance of several BB codes by up to three.
For both codes, this gain translates into a ${\sim}2{-}8\times$ lower logical error rate in circuit-level simulations.

These gains require no additional qubits and no change to the stabilizer generators (i.e. the same connectivity among the physical qubits): only the syndrome-extraction schedule changes.
How much a staggered schedule costs depends on the hardware.
For example, in reconfigurable atom arrays, syndrome extraction for qLDPC codes typically moves all ancillas together~\cite{Bluvstein2026Architectural}, so a staggered schedule must first be made compatible with these collective moves.
By contrast, in trapped-ion processors such as Helios~\cite{Ransford2025Helios} ions are transported to a small number of gate zones and the syndrome-extraction circuit runs almost sequentially.
The order of the check measurements is then a compilation choice, and a time vortex comes \emph{essentially for free}.

Here, we have focused on memory experiments.
An important open problem is the application of time vortices to logical operations, specifically to a code merged with a logical gadget~\cite{Cross2024Surgery,WilliamsonYoder2024Gauging,He2025Extractors}.
Since the merged code follows a Tanner graph, we expect that time vortices can be applied to these gadgets as well.

Nevertheless, we expect time vortices to be beneficial even when only applied to idle memory.
In a large computation, many memory regions are idle while others perform logical operations~\cite{Gidney2025MillionQubits}, and time vortices could lower the logical error rate of these idle regions.
Such regions are likely to use dense, high-rate codes such as Kasai~\cite{Kasai2026Orthogonality} and mitten~\cite{BhardwajEtAl2026Mitten} codes.
Extending time vortices to these codes, and to other families such as lifted-product~\cite{PanteleevKalachev2022LiftedProduct}, balanced-product~\cite{BreuckmannEberhardt2021BalancedProduct}, and fiber-bundle~\cite{HastingsHaahODonnell2021} codes, is a natural next step.

More broadly, our results show that the syndrome-extraction schedule, usually treated as fixed, is itself a resource: choosing when each check is measured can improve a code without changing the code itself.

\section*{Acknowledgements}

We thank Erez Berg, Fernando Pastawski and Yotam Vaknin for helpful discussions. A.R. acknowledges the support of the ISF and the Directorate for
Defense Research and Development (DDR\&D), the Israel Innovation Authority and the Schwartzmann university chair.

\section*{Author contributions}

S.J. and G.K. conceived and led the project under the supervision of A.R. All authors contributed to ideas and discussions. The authors acknowledge the use of AI tools for assistance with code generation and writing. All AI assistance was closely supervised, and all generated code was checked for correctness.

\section*{Data availability}

The scripts used in this paper and the generated data are available on Zenodo~\cite{jacoby2026zenodo}.

\appendix

\section{Full list of Bivariate Bicycle codes tested} \label{sec:full_BB_list}

Table~\ref{tab:bb_codes} lists every BB code we tested and Table~\ref{tab:bb_all_vortices} gives the circuit distance under phenomenological noise for the best vortex of each.

\begin{table}[htb]
  \centering
  \begin{tabular}{lcccccc}
    \hline
    Code & $\ell$ & $m$ & $A$ & $B$ & Scanned & Compiling \\
    \hline
    $[[14,6,2]]$ & 7 & 1 & $1+x^2+x^3$ & $1+x^2+x^3$ & 4 & 3 \\
    $[[18,8,2]]$ & 3 & 3 & $1+y+y^2$ & $1+x+x^2$ & 5 & 0 \\
    $[[28,6,4]]$ & 7 & 2 & $y+x^2+x^3$ & $1+x^2+x^3$ & 8 & 3 \\
    $[[36,8,4]]$ & 6 & 3 & $x^3+y+y^2$ & $1+x+x^2$ & 10 & 0 \\
    $[[42,6,6]]$ & 7 & 3 & $1+x^2+x^3y$ & $1+x^2+x^3y^2$ & 11 & 5 \\
    $[[54,8,6]]$ & 9 & 3 & $x^3+y+y^2$ & $1+x+x^2$ & 14 & 3 \\
    $[[62,10,6]]$ & 31 & 1 & $1+x^6+x^{27}$ & $1+x^{15}+x^{24}$ & 16 & 2 \\
    $[[72,12,6]]$ & 6 & 6 & $x^3+y+y^2$ & $y^3+x+x^2$ & 20 & 1 \\
    $[[56,6,8]]$ & 7 & 4 & $1+x^2+x^3y^2$ & $1+x^2y+x^3$ & 15 & 3 \\
    $[[70,6,8]]$ & 7 & 5 & $y+x^2y^4+x^3y$ & $y^4+x^2+x^3$ & 18 & 7 \\
    $[[72,8,8]]$ & 12 & 3 & $x^9+y+y^2$ & $1+x^4+x^{11}$ & 19 & 4 \\
    $[[84,6,10]]$ & 7 & 6 & $1+x^2y^3+x^3y^2$ & $1+x^2+x^3y$ & 22 & 5 \\
    $[[90,8,10]]$ & 15 & 3 & $x^9+y+y^2$ & $1+x^7+x^2$ & 23 & 7 \\
    $[[108,8,10]]$ & 9 & 6 & $x^3+y+y^2$ & $y^3+x+x^2$ & 28 & 5 \\
    $[[124,10,10]]$ & 31 & 2 & $y+x^6+x^{27}$ & $1+x^{15}+x^{24}$ & 32 & 9 \\
    $[[126,8,10]]$ & 21 & 3 & $x^9+y+y^2$ & $1+x+x^8$ & 32 & 11 \\
    $[[98,6,12]]$ & 7 & 7 & $1+x^2y^2+x^3y$ & $1+x^2+x^3y^2$ & 25 & 7 \\
    $[[112,6,12]]$ & 7 & 8 & $1+x^2y^5+x^3y$ & $1+x^2y^6+x^3y^5$ & 29 & 6 \\
    $[[144,12,12]]$ & 12 & 6 & $x^3+y+y^2$ & $y^3+x+x^2$ & 38 & 6 \\
    $[[144,8,12]]$ & 24 & 3 & $1+y+x^{21}y^2$ & $1+x^{22}+x^{17}$ & 37 & 9 \\
    \hline
  \end{tabular}
  \caption{All Bivariate Bicycle codes tested, taken from Ref.~\cite{symons2026sequencesbivariatebicyclecodes}. ``Scanned'' is the number of vortex classes tried (one representative per class, with $w \sim -w$ identified, including $w=0$); ``Compiling'' is the number of nonzero vortices whose circuit has deterministic detectors in both bases. 
  }
  \label{tab:bb_codes}
\end{table}

\begin{table}[htb]
  \centering
  \footnotesize
  \setlength{\tabcolsep}{2.5pt}
  \begin{minipage}[t]{0.477\linewidth}
  \centering
  \begin{tabular}[t]{lcccc}
    \hline
    Code & Vortex $w$ & $\max|\tau|$ & $d$ & Raise \\
    \hline
    $[[14,6,2]]$ & \multicolumn{4}{c}{\emph{no vortex raises the distance}} \\
    \hline
    $[[18,8,2]]$ & \multicolumn{4}{c}{\emph{no compiling vortex}} \\
    \hline
    $[[28,6,4]]$ & \multicolumn{4}{c}{\emph{no vortex raises the distance}} \\
    \hline
    $[[36,8,4]]$ & \multicolumn{4}{c}{\emph{no compiling vortex}} \\
    \hline
    $[[42,6,6]]$ & \multicolumn{4}{c}{\emph{no vortex raises the distance}} \\
    \hline
    $[[54,8,6]]$ & $(-2,-1,-2,-2)$ & 0.444 & 7 & $+1$ \\
    \hline
    $[[62,10,6]]$ & $(-7,-3,-4,-5)$ & 0.290 & 7 & $+1$ \\
    \hline
    $[[72,12,6]]$ & $(-2,-2,-1,-2)$ & 0.333 & 7 & $+1$ \\
    \hline
    $[[56,6,8]]$ & \multicolumn{4}{c}{\emph{no vortex raises the distance}} \\
    \hline
    $[[70,6,8]]$ & $(-5,-4,-1,-4)$ & 0.286 & 10 & $+2$ \\
    \hline
    $[[72,8,8]]$ & $(-1,-3,-1,-2)$ & 0.333 & 9 & $+1$ \\
    \hline
    $[[84,6,10]]$ & $(-2,-2,-3,-2)$ & 0.429 & 12 & $+2$ \\
    \hline
    $[[90,8,10]]$ & $(-7,-4,-2,-5)$ & 0.467 & 11 & $+1$ \\
    \hline
    $[[108,8,10]]$ & $(-4,-3,-2,-4)$ & 0.444 & 13 & $+3$ \\
    \hline
  \end{tabular}
  \end{minipage}\hfill
  \begin{minipage}[t]{0.52\linewidth}
  \centering
  \begin{tabular}[t]{lcccc}
    \hline
    Code & Vortex $w$ & $\max|\tau|$ & $d$ & Raise \\
    \hline
    $[[124,10,10]]$ & $(-2,-1,-1,0)$ & 0.274 & 11 & $+1$ \\
    \hline
    $[[126,8,10]]$ & $(-8,-3,-5,-7)$ & 0.381 & 12 & $+2$ \\
    \hline
    $[[98,6,12]]$ & $(-3,-3,-4,-4)$ & 0.429 & 14 & $+2$ \\
    \hline
    $[[112,6,12]]$ & $(-4,-1,0,-2)$ & 0.286 & 14 & $+2$ \\
    \hline
    $[[144,12,12]]$ & $(-1,-1,0,0)$ & 0.333 & $[10,13]$ & open \\
     & $(-1,-2,-1,-1)$ & 0.417 & $[10,13]$ & open \\
     & $(-1,-1,-1,-1)$ & 0.417 & $[10,13]$ & open \\
    \hline
    $[[144,8,12]]$ & $(-1,1,0,0)$ & 0.333 & $[10,14]$ & open \\
     & $(-1,0,0,0)$ & 0.375 & $[10,13]$ & open \\
     & $(-5,0,-2,-3)$ & 0.417 & $[10,14]$ & open \\
     & $(-2,-1,-1,-2)$ & 0.417 & $[10,14]$ & open \\
     & $(-5,-1,-3,-4)$ & 0.458 & $[10,15]$ & open \\
     & $(-4,-1,-2,-3)$ & 0.333 & $[9,14]$ & open \\
     & $(-3,-1,-1,-2)$ & 0.333 & $[9,14]$ & open \\
    \hline
  \end{tabular}
  \end{minipage}
  \caption{Best vortex of each code in Table~\ref{tab:bb_codes} under phenomenological noise: the one with the largest proven raise, with ties broken by the smallest $\max_i|\tau_i|$. Baseline ($w=0$) distances are exact for all codes. A single value of $d$ means the MIP was solved to optimality in both bases; an interval $[\ell, u]$ gives the proven lower bound and the best solution found. For codes with no proven raise, every vortex whose result is still open is listed.}
  \label{tab:bb_all_vortices}
\end{table}

\section{Distance profile}
\label{app:distance_profile}

For codes with more than one logical qubit, the distance can vary across the logical space. This means that a time vortex can raise the distance of some logicals but not others. In this section we present the concept of \emph{distance profile}, and use it to analyze the distance increases of three BB codes under the vortices we tested (Table~\ref{tab:distance_profiles}).

Consider a circuit with $k$ logical observables and a fixed noise model. A \emph{fault set} $F$ is a set of elementary faults of the noise model, and its weight $|F|$ is the number of faults it contains. A fault set is \emph{undetectable} if it triggers no detector. The \emph{logical action} of an undetectable fault set $F$ is the vector $a(F) \in \mathbb{F}_2^k$ whose $i$-th entry is $1$ if and only if $F$ flips the $i$-th observable. Detectors and observables are linear in the faults, so the symmetric difference of two undetectable fault sets is undetectable and $a(F \triangle F') = a(F) + a(F')$. We assume that every logical class can be flipped by some undetectable fault set\footnote{If the noise model is degenerate, so that some logical classes cannot be flipped by any undetectable fault set, the minimization in Definition~\ref{def:distance_profile} has no solution from some step $r$ onward. These logicals have infinite distance, and we set $d_r = \dots = d_k = \infty$. Lemma~\ref{lem:distance_profile} remains valid with the convention $\min \emptyset = \infty$.}.

\begin{definition}[Distance profile]
  \label{def:distance_profile}
  Set $U_0 = \{0\}$. For $r = 1, \dots, k$, let $F_r$ be an undetectable fault set of minimum weight among those whose logical action lies outside $U_{r-1}$, and set
  \begin{equation}
    d_r = |F_r|, \qquad U_r = \operatorname{span}\{a(F_1), \dots, a(F_r)\}.
  \end{equation}
  The \emph{distance profile} of the circuit is the sequence $(d_1, \dots, d_k)$.
\end{definition}

In words, $d_1$ is the ordinary circuit distance, and $d_{r+1}$ is the weight of the cheapest logical error that is independent of the $r$ logical errors already found. Note that step $r$ excludes the whole span $U_{r-1}$, and not only the actions $a(F_1), \dots, a(F_{r-1})$ themselves: a sum of actions already found is not a new logical direction. Since $U_{r-1} \subseteq U_r$, the minimization at each step runs over a smaller set than at the previous one, so $d_1 \le d_2 \le \dots \le d_k$.

The definition involves a choice, since several fault sets can attain the minimum at each step, and different choices lead to different subspaces $U_r$. The following lemma shows that the profile does not depend on this choice.

\begin{lemma}
  \label{lem:distance_profile}
  For an integer $t \ge 0$, let
  \begin{equation}
    V_t = \operatorname{span}\{\, a(F) : F \text{ undetectable},\ |F| \le t \,\} \subseteq \mathbb{F}_2^k .
  \end{equation}
  Then, for every $r = 1, \dots, k$ and every choice of the minimizers $F_1, \dots, F_k$ in Definition~\ref{def:distance_profile},
  \begin{equation}
    \label{eq:profile_jumps}
    d_r = \min\{\, t : \dim V_t \ge r \,\}.
  \end{equation}
  In particular, the distance profile is independent of the choice of minimizers, and it is invariant under a change of basis of the logical observables.
\end{lemma}

\begin{proof}
  Fix a choice of minimizers. By construction $a(F_i) \notin U_{i-1}$ for every $i$, so $\dim U_r = r$. Each of $F_1, \dots, F_r$ has weight at most $d_r$, so $U_r \subseteq V_{d_r}$ and therefore $\dim V_{d_r} \ge r$. Conversely, let $t < d_r$. By the minimality of $F_r$, every undetectable fault set of weight at most $t$ has its logical action in $U_{r-1}$. Hence $V_t \subseteq U_{r-1}$ and $\dim V_t \le r - 1$. Together these give Eq.~\eqref{eq:profile_jumps}. Its right-hand side makes no reference to the minimizers, which proves the first claim. For the second, a change of basis of the logical observables acts on $\mathbb{F}_2^k$ by an invertible linear map $M$, which sends each $a(F)$ to $M a(F)$ and each $V_t$ to $M V_t$, and leaves $\dim V_t$ unchanged.
\end{proof}

The distance profile has $k$ entries, one per independent logical direction; it is not the list of minimum weights of all $2^k - 1$ nontrivial logical classes. By Lemma~\ref{lem:distance_profile}, the subspaces $V_t$ are themselves defined without reference to a basis. A profile such as $(6,6,6,6,7,7,7,7)$ thus identifies a canonical $4$-dimensional subspace $V_6$ of logical classes that can be flipped by six faults, while every class outside it requires at least seven.

Table~\ref{tab:distance_profiles} lists the distance profiles of three BB codes under phenomenological noise.
Without a vortex, every profile is flat.
A vortex that raises the distance can lift the profile uniformly, as for the $[[54,8,6]]$ and $[[62,10,6]]$ codes, or unevenly, as for the $[[72,12,6]]$ code: there, seven faults flip classes spanning an $8$-dimensional subspace $V_7$, and every class outside $V_7$ needs at least eight.
A vortex can also lift part of the logical space without raising the distance.
For the $[[54,8,6]]$ code, $w=(-1,0,-1,-1)$ and $w=(-1,-1,-1,-1)$ both leave a $4$-dimensional subspace $V_6$ at weight $6$ and lift every other class to at least $7$.
The second is the non-raising example of Fig.~\ref{fig:bb_holonomy}(c2), whose representative has zero holonomy on every cycle and therefore survives at weight $6$.

\begin{table}[htb]
  \centering
  \begin{tabular}{llc}
    \hline
    Code & Vortex $w$ & Distance profile \\
    \hline
    $[[54,8,6]]$  & $(0,0,0,0)$     & $(6^{8})$ \\
                  & $(-1,0,-1,-1)$  & $(6^{4},7^{4})$ \\
                  & $(-1,-1,-1,-1)$ & $(6^{4},7^{4})$ \\
                  & $(-2,-1,-2,-2)$ & $(7^{8})$ \\
    \hline
    $[[62,10,6]]$ & $(0,0,0,0)$     & $(6^{10})$ \\
                  & $(-7,-3,-4,-5)$ & $(7^{10})$ \\
    \hline
    $[[72,12,6]]$ & $(0,0,0,0)$     & $(6^{12})$ \\
                  & $(-2,-2,-1,-2)$ & $(7^{8},8^{4})$ \\
    \hline
  \end{tabular}
  \caption{Distance profiles under phenomenological noise, computed exactly by MIP for $15$ noisy rounds between $12$ noiseless rounds on each side. The $X$ and $Z$ bases give identical profiles. An exponent denotes multiplicity, e.g., $(6^{4},7^{4}) = (6,6,6,6,7,7,7,7)$.}
  \label{tab:distance_profiles}
\end{table}

\bibliographystyle{quantum}
\bibliography{bib}

\end{document}